\documentclass[journal,9pt]{IEEEtran}
\usepackage{amsmath,amsfonts}
\usepackage{amssymb}
\usepackage{algorithmic}
\usepackage{algorithm}
\usepackage{array}
\usepackage{textcomp}
\usepackage{stfloats}
\usepackage{url}
\usepackage{verbatim}
\usepackage{graphicx}
\usepackage{cite}
\usepackage{xcolor}
\usepackage[caption=false]{subfig}
\usepackage[nolist,nohyperlinks]{acronym}
\usepackage{booktabs}

\begin{acronym}
    \acro{MoM}{method of moments}
    \acro{CLT}{central limit theorem}
    \acro{RV}{random variable}
    \acro{CTF}{channel transfer function}
    \acro{ML}{maximum likelihood}
    \acro{PDF}{probability density function}
    \acro{GA}{genetic algorithm}
    \acro{MSE}{mean squared error}
    \acro{KDE}{kernel density estimation}
    \acro{MC}{Monte Carlo}
    \acro{AWGN}{additive white Gaussian noise}
    \acro{SNR}{signal-to-noise ratio}
    \acro{CDF}{cumulative distribution function}
    \acro{nLoS}{non-line-of-sight}
    \acro{Tx}{transmitter}
    \acro{Rx}{receiver}
    \acro{MPC}{multipath component}
    \acro{LoS}{line-of-sight}
    \acro{MIMO}{multiple-input multiple-output}
    \acrodefplural{KPI}[KPIs]{key performance indicators}
    \acro{BER}{bit error rate}
\end{acronym}

\begin{document}

\title{On the Limitations of the Non-Coherent \\ Ricean K-factor Estimation Methods}

\author{Juan E. Galeote-Cazorla, Alejandro Ramírez-Arroyo, Andrés Biedma-Pérez, \\ Vicent M. Rodrigo Peñarrocha, Lorenzo Rubio and Juan F. Valenzuela-Valdés

\thanks{This work has been supported by grant PID2024-157242OB-C44 funded by MICIU/AEI/10.13039/501100011033 by ERDF/EU. It has been also supported by grant EQC2025.009649 funded by MICIU/AEI/10.13039/501100011033 by ERDF/EU and by Consejería de Universidad, Investigación e Innovación of Junta de Andalucía through grant DGP\_PIDI\_2024\_00736. In part, it has been also supported by the pre-doctoral grant FPU22/03392 funded by MCIU (\textit{Corresponding author: Juan E. Galeote-Cazorla}). 
    
Juan E. Galeote-Cazorla, Alejandro Ramírez-Arroyo, and Juan F. Valenzuela-Valdés are with the Department of Signal Theory, Telematics and Communications, Research Centre for Information and Communication Technologies (CITIC-UGR), University of Granada, 18071, Granada, Spain (e-mails: juane@ugr.es; alera@ugr.es; juanvalenzuela@ugr.es).

Vicent M. Rodrigo Peñarrocha and Lorenzo Rubio are with the Antennas and Propagation Laboratory, iTEAM Research Institute, Universitat Politècnica de València, 46022 Valencia, Spain (e-mail: vrodrigo@dcom.upv.es; lrubio@dcom.upv.es).}}


\markboth{IEEE WIRELESS COMMUNICATIONS LETTERS, VOL. xx, NO. x, xxxx 20xx}{IEEE WIRELESS COMMUNICATIONS LETTERS, VOL. xx, NO. x, xxxx 20xx}


\maketitle

\begin{abstract}

The Ricean K-factor is a key parameter for characterising wireless channels, and non-coherent estimators are widely used owing to their simplicity, although their accuracy degrades for low K-factors. This letter defines the lowest reliably estimable K-factor in terms of a maximum admissible error and a reliability probability, and evaluates it for four non-coherent estimators versus the number of samples. The impact of additive white Gaussian noise on this lower bound is analysed numerically and asymptotically in closed form, for both unknown and known signal-to-noise ratio. The results provide a clear criterion to assess whether a K-factor estimate is reliable.
\end{abstract}


\section{Introduction}
\IEEEPARstart{T}{he} performance of wireless systems is mostly governed by the characteristics of the propagation channel established between \ac{Tx} and \ac{Rx} \cite{ref:Molisch2011}. Consequently, determining the properties of the wireless channel is key to properly deploying a system according to the application needs. Depending on the level of detail, the characterisation can focus on channel modelling or condensed parameter estimation \cite{ref:3GPP38901}. The latter is especially valuable since it allows general channel characteristics, such as small-scale effects, to be inferred from a reduced number of metrics, including coherence bandwidth, delay spread, and the Ricean \mbox{$K$-factor} \cite{ref:Molisch2011}.

In this context, the Ricean \mbox{$K$-factor} is especially relevant. This parameter, associated with the Ricean channel model, represents the power ratio between the specular \ac{MPC} and the diffuse contributions \cite{ref:Rice1948}. Its most immediate application is to distinguish between \ac{LoS} and \ac{nLoS} scenarios \cite{ref:Hall2022}. Nevertheless, it also serves as a fundamental metric to evaluate the performance of \ac{MIMO} systems. Moreover, several \acp{KPI}, such as outage probability or \ac{BER}, depend on the value of the \mbox{$K$-factor} \cite{ref:Mukherjee2017,ref:Simon2005}. Additionally, it is used to assess the field uniformity and stirring efficiency of reverberation chambers \cite{ref:Holloway2006,ref:Lemoine2011,ref:Wang2014,ref:Sanchez-Heredia2011}.

In the literature, \mbox{$K$-factor} estimation approaches can be broadly classified into coherent and non-coherent methods. The former exploit the complex information, that is, both magnitude and phase \cite{ref:Chen2005,ref:Baddour2008,ref:Leturc2020}. These methods have been shown to provide more accurate results than non-coherent approaches \cite{ref:Tepedelenlioglu2003}. Nevertheless, they require more complex measurement equipment, able to record the phase of the received signal, and specific conditions, such as the phase stability of the \ac{LoS} component, to be applicable \cite{ref:Chen2005}. Consequently, experimental works usually rely on non-coherent methods, which are based exclusively on the envelope distribution \cite{ref:Greenstein1999,ref:Abdi2001,ref:Talukdar1991}. Both methodologies, and particularly non-coherent ones, lack accuracy when estimating low \mbox{$K$-factors} \cite{ref:Tepedelenlioglu2003}. Previous studies have predominantly characterised the performance of K-factor estimators in terms of bias, variance, Cramér–Rao bounds, and estimation uncertainty. However, a unified framework explicitly relating the range of reliably estimable K-factors to the sample size, an admissible estimation error, a prescribed reliability probability, and the measurement SNR remains insufficiently explored. In addition, the presence of noise is another factor in the wireless channel that can affect the estimation of the \mbox{$K$-factor}. Specifically, in the presence of \ac{AWGN}, the effective \mbox{$K$-factor} of the channel is degraded by the addition of noise power to the diffuse power. In this context, several works propose joint estimation approaches for both the \mbox{$K$-factor} and the \ac{SNR}, although most are restricted to coherent methodologies \cite{ref:Chen2005_noisy,ref:Beaulieu2005}.

In this work, the limitations of non-coherent methods for \mbox{$K$-factor} estimation are addressed. Specifically, a formal definition of the lowest reliably estimable \mbox{$K$-factor} is formulated in terms of the maximum admissible error and the probability of obtaining a reliable estimate. Through \ac{MC} simulations, four benchmark methods are evaluated: (i) second- and fourth-order \ac{MoM}, (ii) first- and second-order \ac{MoM}, (iii) \ac{ML} estimation, and (iv) \ac{CDF} fitting. The lower bound of the reliably estimable \mbox{$K$-factor} is obtained as a function of the number of independent samples. In addition, a formal analysis of \ac{AWGN} effects is presented, with a focus on the lowest reliably estimable \mbox{$K$-factor}. The dependence of this lower bound on noise is analysed, providing both numerical and asymptotic relations with respect to the \ac{SNR}, whether it is unknown or known. Overall, this work establishes a solid basis to validate the reliability of \mbox{$K$-factor} estimates through a straightforward comparison of the estimate against a well-defined bound.


\section{The Ricean Channel and $K$-factor Estimators}
Ray-based fading models assume that the wireless channel $H$ can be represented as the superposition of $M$ waves in the form
\begin{equation}
    H = \sum_{m=1}^M V_m \exp(j\phi_m),
\end{equation}
where $V_m$ and $\phi_m$ denote the amplitude and phase of the $m$-th wave, respectively, and $H$ is the channel transfer function \cite{ref:Durgin2002}. These waves can be split into $N$ specular and $P$ diffuse components, with $M = N + P$, as follows:
\begin{equation}\label{eq:channel_model}
    H = \sum_{n=1}^N V_n \exp(j\phi_n) + \underbrace{\sum_{p=1}^P V_p \exp(j\phi_p)}_Z.
\end{equation}
According to the \ac{CLT}, when the number of diffuse components $P$ is sufficiently large, the second term $Z \triangleq \sum_{p=1}^P V_p \exp(j\phi_p)$ can be approximated as a zero-mean complex Gaussian \ac{RV} with variance $2\sigma^2$. For $N = 1$, constant amplitude $V_1 = V$, and uniformly distributed phase $\phi_1 = \phi \sim \mathcal{U}(-\pi, \pi)$, the Ricean model naturally emerges. This model is fully characterised by the total average power $\Omega = \mathrm{E}[\vert{}H\vert{}^2] = V^2 + 2\sigma^2$, and the well-known \mbox{$K$-factor}, defined as the power ratio between the specular and diffuse components:
\begin{equation}\label{eq:K-factor_def}
    K \triangleq \frac{V^2}{2\sigma^2}.
\end{equation}
Consequently, the \ac{PDF} of the envelope $R = \vert{}H\vert{}$ can be written in closed form as
\begin{multline}\label{eq:Ricean_PDF}
f_R(r) = \frac{2(K + 1)r}{\Omega} \exp\left( -K - \frac{(K + 1)r^2}{\Omega} \right) \\
\times I_0\left( 2r \sqrt{\frac{K(K + 1)}{\Omega}} \right), \quad r \ge 0,
\end{multline}
where $I_0(\cdot)$ represents the modified Bessel function of the first kind and order zero \cite{ref:Durgin2002}. Conversely, the \ac{CDF} can be expressed in terms of the first-order Marcum $Q$-function \cite{ref:Simon2005}:
\begin{equation}\label{eq:Ricean_CDF}
    F_R(r) = 1 - Q_1\left(\sqrt{2K}, r\sqrt{\frac{2(K+1)}{\Omega}}\right), \quad r \ge 0.
\end{equation}

The estimation of $K$ is of particular interest in experimental wireless channel characterisation. For frequency-domain measurements, non-coherent methods are typically applied to estimate the \mbox{$K$-factor} from samples acquired from the channel transfer function. Among the most widely adopted approaches are: (i) second- and fourth-order \ac{MoM} \cite{ref:Greenstein1999}, (ii) first- and second-order \ac{MoM} \cite{ref:Talukdar1991}, (iii) \ac{ML} estimation \cite{ref:Marzetta1995}, and (iv) Ricean \ac{PDF}/\ac{CDF} fitting \cite{ref:Galeote-Cazorla2025}. All these methods rely on the $L$ samples of a measured transfer function $\tilde{H}[l]$ under the assumptions of wide-sense stationarity within the measured bandwidth and of statistical independence among samples. Correlated samples degrade the estimates \cite{ref:Tepedelenlioglu2003,ref:Abdi2001}. In that case, $L$ should be replaced by the equivalent number of independent samples \cite{ref:Baddour2008}.

The second- and fourth-order \ac{MoM} \cite{ref:Greenstein1999}, henceforth denoted as MoM(2,4), estimates the sample mean power and sample power variance from $\tilde{H}[l]$ as
\begin{equation}
    G_a = \frac{1}{L}\sum_{l=1}^{L}|\tilde{H}[l]|^2,
\end{equation}
\begin{equation}
    G_v = \frac{1}{L-1}\left(\sum_{l=1}^{L}|\tilde{H}[l]|^4 - L G_a^2\right).
\end{equation}
Then, the \mbox{$K$-factor} estimate is obtained as follows:
\begin{equation}
    \hat{K} = \frac{\sqrt{G_a^2 - G_v}}{G_a - \sqrt{G_a^2-G_v}}.
\end{equation}
This estimator is widely adopted owing to its simple closed-form expression. Conversely, the first- and second-order \ac{MoM} \cite{ref:Talukdar1991}, henceforth denoted as MoM(1,2), requires numerically solving the relation
\begin{multline}
\frac{\mu}{\sqrt{\Omega}} = \frac{\sqrt{\pi}}{2\sqrt{1+K}} \exp\left(-\frac{K}{2}\right) \\
\times \left[ (1 + K) I_0\left(\frac{K}{2}\right) + K I_1\left(\frac{K}{2}\right) \right],
\end{multline}
where $I_1(\cdot)$ denotes the modified Bessel function of the first kind and order one, and $\mu$ and $\Omega$ are the first- and second-order moments of $|H|$, which are estimated via their sample counterparts as
\begin{equation}
    \hat{\mu} = \frac{1}{L}\sum_{l=1}^{L}|\tilde{H}[l]|, \qquad \hat{\Omega} = G_a =\frac{1}{L}\sum_{l=1}^{L}|\tilde{H}[l]|^2.
\end{equation}
The \ac{ML} and fitting approaches rely on the distribution of the Ricean channel to estimate the \mbox{$K$-factor}. Specifically, the \ac{ML} method derives the following expressions to iteratively estimate $V$ and $\sigma^2$ \cite{ref:Marzetta1995}:
\begin{equation}
    \hat{V}_{i+1} = \frac{1}{L}\sum_{l=1}^{L} |\tilde{H}[l]| \, \frac{I_1\!\left(\dfrac{\hat{V}_i|\tilde{H}[l]|}{\hat{\sigma}_i^2}\right)}{I_0\!\left(\dfrac{\hat{V}_i|\tilde{H}[l]|}{\hat{\sigma}_i^2}\right)},
\end{equation}
\begin{equation}
    \hat{\sigma}_{i+1}^2 = \frac{1}{2L}\sum_{l=1}^{L} |\tilde{H}[l]|^2 - \frac{\hat{V}_{i+1}^2}{2},
\end{equation}
where the subscript $i$ denotes the $i$-th iteration. The algorithm iterates until convergence and subsequently computes $\hat{K}$ via \eqref{eq:K-factor_def}. Conversely, \ac{PDF}/\ac{CDF} fitting estimates $\hat{K}$ as the value that minimises the discrepancy between the theoretical \ac{PDF}/\ac{CDF} \eqref{eq:Ricean_PDF}--\eqref{eq:Ricean_CDF} and the empirical \ac{PDF}/\ac{CDF} of the samples $|\tilde{H}[l]|$. Although this optimisation can be performed in several ways, a global-to-local search is employed in this work to minimise the \ac{MSE} between the empirical and theoretical \acp{CDF}, $\hat{F}_{R}$ and $F_R$, respectively\footnote{The empirical \ac{CDF} is estimated from the channel transfer function samples via the Kaplan--Meier estimator \cite{ref:Cox1984}.}. That is,
\begin{equation}
\hat{K} = \underset{K\in\mathcal{K}(K_0,K_f)}{\arg\min}\mathrm{MSE}\!\left(\hat{F}_R(r),F_{R}(r;K,\hat{\Omega})\right),
\end{equation}
where $\mathcal{K}(K_0,K_f)$ defines the search space of the fitting procedure, bounded by $K_0$ and $K_f$, with $K_f>K_0$ \cite{ref:Galeote-Cazorla2025}. Herein, the search space is defined between $K_0=-40$\,dB and $K_f=35$\,dB.

\section{Lower Bounds of K-Factor Estimators}
Non-coherent methods are accurate as long as the \mbox{$K$-factor} is sufficiently high. However, their accuracy degrades as the true value of $K$ decreases \cite{ref:Tepedelenlioglu2003}. Consequently, there exists a lower limit on the \mbox{$K$-factor} that can be reliably estimated depending on the number of samples $L$. In the empirical characterisation of wireless channels, this limitation is especially relevant, since \mbox{$K$-factors} below this limit cannot be used to draw conclusions about the channel. Thus, quantitatively determining this lower bound $K_{\mathrm{min}}$ becomes essential to provide experimental researchers with a clear criterion for accepting the results of a \mbox{$K$-factor} estimation. A precise definition of $K_{\mathrm{min}}$ relies on accounting for the probability $p$ that an estimated value $\hat{K}$ differs from the true value $K$ by at most a certain tolerance $\varepsilon$. Mathematically,
\begin{equation}
    K_{\mathrm{min}}(\varepsilon,p) = \min\left\{K : P(|\hat{K} - K| \leq \varepsilon)\geq p\right\},
\end{equation}
where all \mbox{$K$-factors} are expressed in decibels.

To determine the lower bounds of the non-coherent estimation methods, \ac{MC} simulations were performed using the channel model in \eqref{eq:channel_model}. Specifically, a minimum of $C\geq4000$ channel realisations $\tilde{H}_c[l]$ were generated, searching for $K_{\mathrm{min}}$ over the interval from $-40$\,dB to $35$\,dB with a resolution of $0.1$\,dB, and for 13 sample sizes $L$ logarithmically spaced from $10^2$ to $10^5$. All simulation parameters are summarised in Table~\ref{tab:sim_parameters}. Subsequently, each of the four methods was applied to estimate the \mbox{$K$-factor} of every simulated channel, and $K_{\mathrm{min}}$ was obtained for tolerable errors $\varepsilon\in\{0.5,1.0,3.0\}$\,dB and probabilities $p\in\{0.90,0.95,0.99\}$.

\begin{figure}[t!]
    \centering
    \subfloat[MoM(2,4).]{\includegraphics{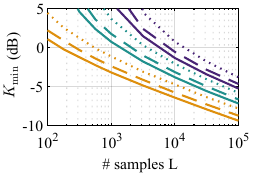}}
    \subfloat[MoM(1,2).]{\includegraphics{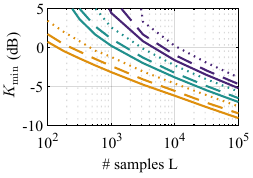}}
    
    \subfloat[\ac{ML}.]{\includegraphics{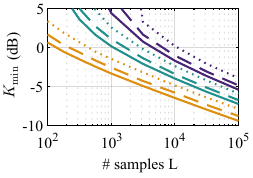}}
    \subfloat[\ac{CDF} fitting.]{\includegraphics{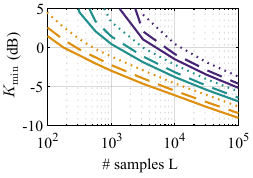}}
    
    \subfloat{\includegraphics{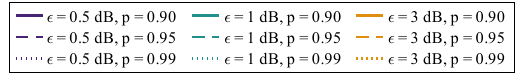}}
    \caption{Lower bound on the estimable \mbox{$K$-factor} as a function of the number of samples $L$ for each estimation method.}
    \label{fig:lower_bound}
\end{figure}

The results obtained for the four estimation algorithms across the different values of $\varepsilon$ and probabilities $p$ are presented in Fig.~\ref{fig:lower_bound}. As expected, the value of $K_{\mathrm{min}}$ decreases as the tolerable error $\varepsilon$ is relaxed, and increases as the probability $p$ becomes more restrictive. Nevertheless, for fixed $\varepsilon$ and $p$, the $K_{\mathrm{min}}$ curves obtained across all four algorithms are very similar. Consequently, the estimation accuracy depends predominantly on the number of samples $L$ \cite{ref:Lemoine2011,ref:Tepedelenlioglu2003}. In particular, the behaviour of $K_{\mathrm{min}}$ with respect to $L$ can be characterised by two regimes: (i) large values of $L$, where $K_{\mathrm{min}}$ decreases logarithmically with $L$, and (ii) small values of $L$, where $K_{\mathrm{min}}$ asymptotically diverges towards infinity as $L$ approaches a critical threshold $L_{\mathrm{min}}$. For $L \leq L_{\mathrm{min}}$, no reliable \mbox{$K$-factor} estimates satisfy the constraints imposed by $p$ and $\varepsilon$.
 
\begin{table}[t!]
    \centering
    \caption{Simulation Parameters to Determine \\ the Lowest Reliable $K$-Factor}
    \label{tab:sim_parameters}
    \begin{tabular}{lc}
        \toprule
        \multicolumn{2}{c}{\textbf{Parameters of \ac{MC} simulations}} \\
        \midrule
        $K$-factors (start / resolution / stop) & $-40$\,dB / $0.1$\,dB / $35$\,dB \\ 
        Number of samples $L$ (start / stop / values) & $10^2$ / $10^5$ / 13, log-spaced \\
        Realisations $C$ per $(K, L)$ pair & $\geq 4000$ \\
        \bottomrule
    \end{tabular}
\end{table}

As a reference case, the results obtained for $\varepsilon=1$\,dB and $p=0.95$ are summarised in Table~\ref{tab:lower_bounds}. As previously noted, the values of $K_{\mathrm{min}}$ are comparable across all estimation methods, with a maximum discrepancy of $0.7$\,dB between MoM(2,4) and ML for $L=10^3$. Increasing the sample size from \mbox{$L=10^3$} to \mbox{$L=10^4$} improves $K_{\mathrm{min}}$ by approximately $4.5$\,dB, whereas increasing it from \mbox{$L=10^4$} to \mbox{$L=10^5$} yields an additional improvement of about $3.5$\,dB. This improvement converges to a slope of $-2.5$\,dB/dec when $L$ is sufficiently large, regardless of the values of $\varepsilon$, $p$, and the estimator used (see Supplementary Material). However, this regime is approached slowly: the local slope is still about $-3.1$\,dB/dec at $L = 10^5$. On the other hand, the critical sample threshold\footnote{This value was determined via an iterative search for each method.} $L_{\mathrm{min}}$ is approximately $152$ for the MoM(2,4), MoM(1,2), and \ac{ML} estimators, whereas for \ac{CDF} fitting it is slightly higher, at $222$ samples. This difference arises because \ac{CDF} fitting relies on the \ac{MSE} as its loss metric, which places less weight on the distribution tails and thereby increases the variance of the resulting estimates \cite{ref:Fernández2025}.

\begin{table}[t!]
    \centering
    \caption{Lower Bound on the Estimable $K$-Factor \\ for Different Sample Sizes ($\varepsilon=1\,\mathrm{dB}$, $p=0.95$)}
    \label{tab:lower_bounds}
    \begin{tabular}{lcccc}
        \toprule
        & & \multicolumn{3}{c}{\textbf{Number of samples $L$}} \\
        \cmidrule(lr){3-5}
        \textbf{Method} & $\boldsymbol{L_{\mathrm{min}}}$ & $\boldsymbol{L = 10^3}$ & $\boldsymbol{L = 10^4}$ & $\boldsymbol{L = 10^5}$ \\
        \midrule
        MoM(2,4) & $152$ & $1.8$\,dB & $-3.1$\,dB & $-6.6$\,dB \\
        MoM(1,2) & $152$ & $1.2$\,dB & $-3.2$\,dB & $-6.5$\,dB \\
        \ac{ML} & $152$ & $1.1$\,dB & $-3.4$\,dB & $-6.7$\,dB \\
        \ac{CDF} fitting & $222$ & $1.5$\,dB & $-3.1$\,dB & $-6.4$\,dB \\
        \bottomrule
    \end{tabular}
\end{table}

\section{Impact of AWGN on $K$-factor Estimation}
\begin{figure}[t!]
    \centering
    \includegraphics[width=0.9\linewidth]{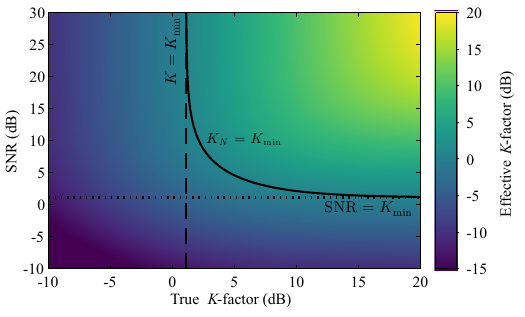}
    \caption{Effective \mbox{$K$-factor} obtained for different values of \ac{SNR} and true $K$.}
    \label{fig:snr_trueKfactor}
\end{figure}

From a practical perspective, when a channel sounder is used to acquire the channel transfer function, noise becomes a critical aspect that must be considered. In general, this can be modelled as \ac{AWGN}. Therefore, the noisy transfer function can be described as
\begin{equation}
    H_N = H + Z_N,
\end{equation}
where $Z_N$ represents the additive noise, with power $P_N$. Depending on the \ac{SNR} of the measurement, defined as $\mathrm{SNR}\triangleq\Omega/P_N$, the \mbox{$K$-factor} is modified by the presence of noise. Particularly, the effective \mbox{$K$-factor}, denoted by $K_N$, is related to the true $K$ and the \ac{SNR} as follows (see also the derivation in Supplementary Material):
\begin{equation}\label{eq:k-effective}
    K_N = \left(\frac{1}{K} + \left[1 + \frac{1}{K}\right]\frac{1}{\mathrm{SNR}}\right)^{-1}.
\end{equation}
This relation implies that the lower the \ac{SNR} is, the lower the effective \mbox{$K$-factor} becomes with respect to the true value. In contrast, the higher the \ac{SNR} is, the closer the values of $K$ and $K_N$ are. Consequently, in \ac{nLoS} scenarios where both the \ac{SNR} and \mbox{$K$-factor} are expected to be low \cite{ref:Hall2022}, this effect has a major impact, since $K_N$ might fall below $K_{\rm min}$ even when the true $K$ is greater. Fig.~\ref{fig:snr_trueKfactor} illustrates the effective $K_N$ in terms of the \ac{SNR} and true \mbox{$K$-factor} according to \eqref{eq:k-effective}. In addition, this relation is invertible. Therefore, if the \ac{SNR} is known, the true \mbox{$K$-factor} can be obtained as
\begin{equation}\label{eq:k-effective_inv}
    K = \frac{K_N(1 + \mathrm{SNR})}{\mathrm{SNR}-K_N}, \qquad K_N < \mathrm{SNR}.
\end{equation}

To evaluate the impact of noise on \mbox{$K$-factor} estimation, a detailed analysis was conducted for $L=10^3$ using the \ac{ML} estimator as a representative example. Setting $\varepsilon=1$\,dB and $p=0.95$, the minimum reliably estimable \mbox{$K$-factor} is $K_{\rm min} = 1.1$\,dB, as reported in Table~\ref{tab:lower_bounds}. Under this criterion, the region in which the effective factor $K_N$ can be reliably estimated is defined by the inequality $K_N \geq K_{\rm min}$. In Fig.~\ref{fig:snr_trueKfactor}, the solid black curve, obtained by setting $K_N = K_{\rm min} = 1.1$\,dB in \eqref{eq:k-effective_inv}, delineates this reliability boundary and reveals two asymptotic regimes. On the one hand, when the true \mbox{$K$-factor} is close to $K_{\rm min}$, a high \ac{SNR} is required to prevent noise from degrading $K_N$ below the threshold. On the other hand, for large true \mbox{$K$-factors}, the minimum \ac{SNR} required to reliably estimate $K_N$ asymptotically approaches $K_{\rm min}$. Consequently, $K_{\rm min}$ also establishes the minimum \ac{SNR} needed to estimate $K_N$ in channels with strong \mbox{$K$-factors}. These two asymptotic regimes follow directly from taking the limits $K \to +\infty$ and $\mathrm{SNR} \to +\infty$ in \eqref{eq:k-effective}.

\begin{figure*}[b!]
    \centering
    \subfloat{\includegraphics{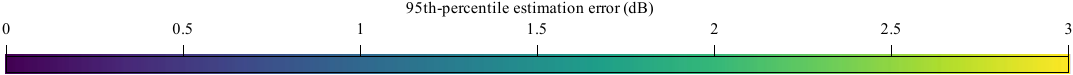}}
    \setcounter{subfigure}{0}
    \subfloat[$|\hat{K}_N - K_N|$.]{
    \includegraphics{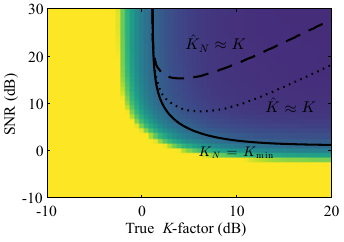}}
    \subfloat[$|\hat{K}_N - K|$.]{
    \includegraphics{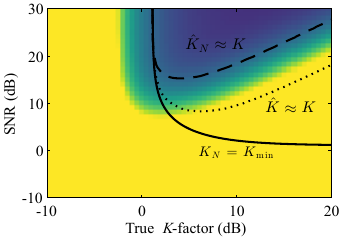}}
    \subfloat[$|\hat{K} - K|$.]{
    \includegraphics{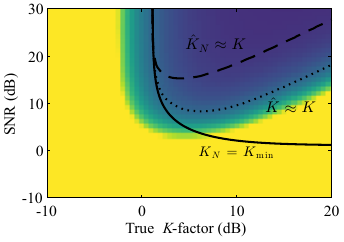}}

    \caption{$95^{\rm th}$ percentile of the \mbox{$K$-factor} estimation error: (a) effective \mbox{$K$-factor}, (b) estimated effective \mbox{$K$-factor} versus true \mbox{$K$-factor}, and (c) true \mbox{$K$-factor}. The error scale is saturated for values higher than $3$\,dB.}
    \label{fig:errors}
\end{figure*}

Even though the region $K_N \geq K_{\rm min}$ defines those pairs of true $K$ and \ac{SNR} for which the estimate is reliable, $K_N$ does not actually represent the true \mbox{$K$-factor}. As aforementioned, if the \ac{SNR} is known, \eqref{eq:k-effective_inv} enables computing the true $K$ of the measured channel. However, the variance of the estimated true $K$ increases with respect to the original estimate obtained directly from the estimators. Therefore, the minimum reliably estimable true \mbox{$K$-factor} changes depending on which \mbox{$K$-factors} are compared. To illustrate this, additional \ac{MC} simulations have been performed for \ac{SNR} values between $-10$\,dB and $30$\,dB and true \mbox{$K$-factors} between $-10$\,dB and $20$\,dB. For each pair, the effective \mbox{$K$-factor} $\hat{K}_N$ was estimated, as well as the true \mbox{$K$-factor} $\hat{K}$ via \eqref{eq:k-effective_inv}. Then, the $95^{\rm th}$ percentiles of the estimation errors have been represented in Fig.~\ref{fig:errors}.

The error $|[\hat{K}_N]_{\rm dB} - [K_N]_{\rm dB}|$ represents the accuracy of the estimation method, as in the previous section. Therefore, as seen in Fig.~\ref{fig:errors}(a), the region where $P(|[\hat{K}_N]_{\rm dB} - [K_N]_{\rm dB}| \leq \varepsilon) \geq p$ corresponds to $K_N \geq K_{\rm min}$, delimited by the curve shown in Fig.~\ref{fig:snr_trueKfactor}. Conversely, when the true \mbox{$K$-factor} is considered the target parameter, two possibilities emerge depending on whether the \ac{SNR} is unknown or known. In the first case, the only available estimate is $\hat{K}_N$, so the analysis must focus on the region where $P(|[\hat{K}_N]_{\rm dB} - [K]_{\rm dB}| \leq \varepsilon) \geq p$. This is represented in Fig.~\ref{fig:errors}(b), where the behaviour clearly changes with respect to the previous case, especially for high values of the true \mbox{$K$-factor}. A higher \ac{SNR} is needed to obtain a reliable \mbox{$K$-factor} closer to the true value of $K$. The minimum \ac{SNR}\footnote{Note that, for a given value of \ac{SNR}, there is not only a lowest reliably estimable true \mbox{$K$-factor}, but also a highest reliably estimable true \mbox{$K$-factor}.} is $15.1$\,dB, which enables reliably estimating a minimum true \mbox{$K$-factor} of $3.9$\,dB. When $K \to +\infty$, the asymptotic behaviour of the boundary tends to a linear increase of unit slope (in decibel scale). If a linear regression of the form $[\mathrm{SNR}]_{\rm dB} = [K]_{\rm dB} + b_0$ is performed, a value $\hat{b}_0 = 7.8$\,dB is obtained, which implies that the difference between the \ac{SNR} and the true \mbox{$K$-factor} has to be, at least, approximately $7.8$\,dB. The second case, when the \ac{SNR} is known, enables estimating the true \mbox{$K$-factor} by applying \eqref{eq:k-effective_inv}. Therefore, the region of interest becomes $P(|[\hat{K}]_{\rm dB} - [K]_{\rm dB}| \leq \varepsilon) \geq p$. As shown in Fig.~\ref{fig:errors}(c), this new region is larger than that of the unknown-\ac{SNR} case, yet remains smaller than that of the effective \mbox{$K$-factor}. Again, an asymptotic linear trend is observed for high values of the true \mbox{$K$-factor} with unit slope and an intercept parameter $\hat{b}_1 = -1.7$\,dB, which is $9.5$\,dB lower than $\hat{b}_0$ obtained in the previous case. In this case, the minimum required \ac{SNR} decreases to $8.3$\,dB for a reliable minimum true \mbox{$K$-factor} of~$5.9$\,dB.

\begin{figure}[t!]
    \centering
    \includegraphics[width=0.9\linewidth]{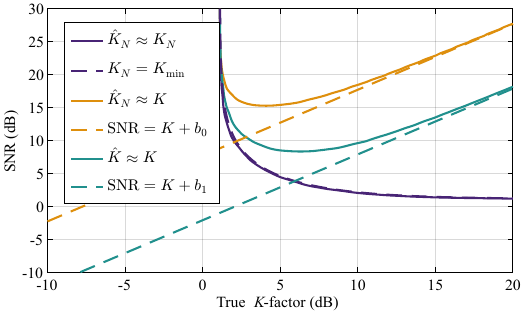}
    \caption{Boundaries of the lowest reliably estimable \mbox{$K$-factor} for the different estimation cases: effective \mbox{$K$-factor}, in purple; estimated effective \mbox{$K$-factor} with respect to the true \mbox{$K$-factor}, in orange; and true \mbox{$K$-factor}, in aqua.}
    \label{fig:boundaries}
\end{figure}

Even though it is not possible to obtain closed-form expressions for the curves of the lowest reliably estimable true \mbox{$K$-factor} under \ac{AWGN} conditions, the asymptotic behaviour can be approximated---the derivation is provided as Supplementary Material. In the $K \to K_{\rm min}(\varepsilon,p)$ regime, the boundary curves in both situations (known and unknown \ac{SNR}) can be described by \eqref{eq:k-effective_inv}, which can be written in logarithmic scale as
\begin{equation}\label{eq:implicitA}
    [\mathrm{SNR}]_{\rm dB} = [K_{\rm min}(\varepsilon,p)]_{\rm dB} + 10\log_{10}\left(\frac{K+1}{K - K_{\rm min}(\varepsilon,p)}\right).
\end{equation}
At finite \ac{SNR}, however, both curves lie above \eqref{eq:implicitA}, since the noise-induced bias and the variance amplification are not negligible. Conversely, for the regime $K \to +\infty$, the linear asymptote with unit slope can be analytically derived:
\begin{equation}
    [\mathrm{SNR}]_{\rm dB} = [K]_{\rm dB} + b_i,
\end{equation}
where $b_i$ represents the intercept term. For the unknown-\ac{SNR} case, the expression is
\begin{equation}
    b_0 = -10\log_{10}\left(10^{\left(\varepsilon - z_p\frac{10}{\log 10}\sqrt{\frac{2}{L}}\right)/10} - 1\right),
\end{equation}
whereas for the known-\ac{SNR} case it is given by
\begin{equation}
    b_1 = -10\log_{10}\left(\frac{\log 10}{10}\frac{\varepsilon}{z_{(1+p)/2}}\sqrt{\frac{L}{2}} - 1\right).
\end{equation}
In both expressions, $z_q$ represents the $q$-th quantile of the standard normal distribution. With these formulas, the theoretical values of the intercepts are $b_0 = 7.7$\,dB and $b_1 = -2.1$\,dB, which differ from the values obtained from the linear regression on the \ac{MC} data by $0.1$\,dB and $0.4$\,dB, respectively. Fig.~\ref{fig:boundaries} shows the \ac{MC} boundary curves and the derived asymptotes, revealing \ac{SNR} differences of $0.7$\,dB and $1.8$\,dB in the unknown- and known-\ac{SNR} curves, respectively, for a true \mbox{$K$-factor} of $10$\,dB.

Finally, to facilitate a practical application of these results, look-up tables are provided as Supplementary Material. For tolerances $\varepsilon \in \{0.5, 1.0, 3.0\}$\,dB, probabilities $p \in \{0.90, 0.95, 0.99\}$, and sample sizes $L \in \{10^3, 10^4, 10^5\}$, these tables report the reliably estimable true \mbox{$K$-factor} interval for \acp{SNR} ranging from $0$\,dB to $40$\,dB, both when the \ac{SNR} is unknown and when it is known and used to correct the estimate. They also report the \ac{SNR} required to reliably estimate a true \mbox{$K$-factor} from $-10$\,dB to $30$\,dB, as well as the minimum \ac{SNR} below which no \mbox{$K$-factor} can be reliably estimated, together with the corresponding true \mbox{$K$-factor} at which this minimum occurs. All values were obtained via \ac{MC} simulations using the \ac{ML} estimator.

\section{Conclusion}
Accurately quantifying the reliability limits of Ricean \mbox{$K$-factor} estimators is essential for validating empirical channel measurements. In this work, the constraints of four non-coherent estimation methods have been formally investigated by defining the lowest reliably estimable \mbox{$K$-factor}, $K_{\mathrm{min}}$, for a maximum admissible error~$\varepsilon$ and reliability probability~$p$. The value of $K_{\mathrm{min}}$ has been estimated for different number $L$ of uncorrelated samples. Furthermore, the impact of \ac{AWGN} on estimation reliability has been characterised numerically and analytically. Additive noise degrades the effective \mbox{$K$-factor}, imposing an additional \ac{SNR}-dependent constraint: near~$K_{\mathrm{min}}$, a high \ac{SNR} is required to prevent noise from pushing the effective \mbox{$K$-factor} below the reliability threshold, whereas for large true \mbox{$K$-factors}, the minimum required \ac{SNR} grows linearly with unit slope in decibel scale. Closed-form asymptotic expressions for the intercepts $b_0$ and $b_1$ have been derived for unknown- and known-\ac{SNR} scenarios, showing that compensating for known \ac{SNR} reduces the required \ac{SNR} margin by nearly $10$\,dB despite variance amplification. Finally, the look-up tables provided as Supplementary Material offer a practical benchmark to assess experimental \mbox{$K$-factor} estimates across diverse sample sizes and noise conditions.

\end{document}


\title{Supplementary Material for the Manuscript: \\ ``On the Limitations of the Non-Coherent \\ Ricean K-factor Estimation Methods''}

\author{Juan E. Galeote-Cazorla, Alejandro Ramírez-Arroyo, Andrés Biedma-Pérez, \\ Vicent M. Rodrigo Peñarrocha, Lorenzo Rubio and Juan F. Valenzuela-Valdés}

\markboth{IEEE WIRELESS COMMUNICATIONS LETTERS}{IEEE WIRELESS COMMUNICATIONS LETTERS}


\maketitle

\section{Asymptotic Behaviour of the Lowest Reliably Estimable $K$-Factor for a Large Number of Samples}
The lowest reliably estimable $K$-factor for a fixed number of samples $L$ is defined as
\begin{equation}
    K_{\mathrm{min}}(\varepsilon,p) = \min\left\{K : P(|\hat{K} - K| \leq \varepsilon)\geq p\right\},
\end{equation}
where $K_{\mathrm{min}}$, $\hat{K}$, $K$, and $\varepsilon$ are expressed in decibels, $\varepsilon$ denotes the maximum acceptable estimation error, and $p$ represents the required probability that the error does not exceed $\varepsilon$. In the main manuscript, Fig.~1 shows that $K_{\mathrm{min}}$ decreases monotonically with the number of samples $L$. Specifically, Table~II indicates that increasing $L$ from $10^3$ to $10^4$ reduces $K_{\mathrm{min}}$ by approximately $4.5$\,dB, whereas a further increase to $10^5$ yields an additional reduction of about $3.5$\,dB. Although the improvement per decade diminishes across this range, it can be shown that, in the asymptotic limit of large $L$, the reduction rate converges to $-2.5$\,dB/dec.

This asymptotic behaviour can be demonstrated by analysing the PDF of the instantaneous power $W=R^2$, which follows directly from $f_R(r)$ via the change of variables $w = r^2$ in (4) of the main manuscript. Introducing the normalized power $X=W/\Omega$ to simplify the notation yields the PDF
\begin{multline}
f_X(x;K) = (K+1)\exp\bigl(-K - (K + 1)x\bigr) \\
\times I_0\left(2\sqrt{K(K + 1)x}\right), \quad x \ge 0.
\end{multline}
Expanding the first factor as a Maclaurin series around $K=0$ up to second order gives
\begin{align}
(K + 1)\exp\bigl(-K - (K + 1)x\bigr) &= (K + 1)e^{-x}\exp\bigl(-K(x + 1)\bigr) \nonumber \\
&= e^{-x}\biggl[1 - Kx + \frac{1}{2}K^2(x^2 - 1) \nonumber \\
&\quad + O(K^3)\biggr].
\end{align}
Similarly, the modified Bessel function of the first kind and order zero admits the series expansion
\begin{align}
I_0\left(2\sqrt{K(K + 1)x}\right) &= 1 + K(K + 1)x \nonumber \\
&\quad + \frac{1}{4}K^2(K + 1)^2x^2 + O(K^3) \nonumber \\
&= 1 + Kx + K^2\left(x + \frac{1}{4}x^2\right) + O(K^3).
\end{align}
Multiplying both series expansions yields the resulting PDF
\begin{equation}
f_X(x;K) = e^{-x}\left[1 + K^2\psi(x) + O(K^3)\right],
\end{equation}
where $\psi(x)$ is defined as
\begin{equation}
\psi(x) = -\frac{x^2}{4} + x - \frac{1}{2}.
\end{equation}

The next step consists of analysing the joint distribution of $L$ independent channel samples. Denoting by $P_K^{(L)}$ and $P_0^{(L)}$ the joint distributions for $K > 0$ and $K = 0$, respectively, the statistical divergence of the Ricean channel with respect to the Rayleigh distribution is quantified by the Kullback--Leibler divergence~\cite{ref:Cover2006}:
\begin{align}
    D_{\mathrm{KL}}\bigl(P_K^{(L)} \,\|\, P_0^{(L)}\bigr) &= L\,D_{\mathrm{KL}}\bigl(P_K^{(1)} \,\|\, P_0^{(1)}\bigr) \nonumber \\
    &= L\,D_{\mathrm{KL}}\bigl(f_X(x; K) \,\|\, f_X(x; 0)\bigr) \nonumber \\
    &= L \int_{0}^{\infty} f_X(x; K) \log\frac{f_X(x; K)}{f_X(x; 0)}\,\mathrm{d}x.
\end{align}
For $K$-factors close to zero, the log-likelihood ratio admits the power series expansion
\begin{equation}
    \log\frac{f_X(x; K)}{f_X(x; 0)} = K^2\psi(x) - \frac{K^4}{2}\psi^2(x) + O(K^5).
\end{equation}
Substituting this expansion together with $f_X(x; K)$ into the integral yields
\begin{align}
    D_{\mathrm{KL}}\bigl(P_K^{(L)} \,\|\, P_0^{(L)}\bigr) &= L \int_{0}^{\infty} e^{-x}\bigl[1 + K^2\psi(x) + O(K^3)\bigr] \nonumber \\
    &\quad \times \left[K^2\psi(x) - \frac{K^4}{2}\psi^2(x) + O(K^5)\right]\mathrm{d}x \nonumber \\
    &= L \int_{0}^{\infty} e^{-x}\left[K^2\psi(x) + \frac{K^4}{2}\psi^2(x)\right]\mathrm{d}x \nonumber \\
    &\quad + O(LK^5).
\end{align}
Noting that $\int_{0}^{\infty} e^{-x}\psi(x)\,\mathrm{d}x = 0$ and $\int_{0}^{\infty} e^{-x}\psi^2(x)\,\mathrm{d}x = 1/4$, the divergence simplifies to
\begin{equation}
    D_{\mathrm{KL}}\bigl(P_K^{(L)} \,\|\, P_0^{(L)}\bigr) = \frac{1}{8}LK^4 + O(LK^5).
\end{equation}
Finally, to reliably distinguish between the Ricean and Rayleigh distributions within the prescribed probability $p$ and tolerance $\varepsilon$, the Kullback--Leibler divergence must exceed a threshold $\gamma(\varepsilon,p) > 0$~\cite{ref:Poor1994}. Neglecting higher-order terms as $K \to 0$ and expressing the resulting threshold $K$-factor in decibels yields
\begin{equation}
    [K_{\mathrm{min}}(\varepsilon,p)]_{\mathrm{dB}} \approx \frac{10}{4}\log_{10}\bigl(8\,\gamma(\varepsilon,p)\bigr) - 2.5\log_{10} L,
\end{equation}
which confirms the asymptotic slope of $-2.5$\,dB/dec mentioned in the main manuscript.

\section{Modified $K$-factor Due to the Presence of AWGN}
The presence of AWGN modifies the $K$-factor observed at the receiver. In particular, denoting $P_N$ as the power of the complex additive noise $Z_N$, the effective $K$-factor of the noisy channel $H_N$ is given by
\begin{equation}
    K_N = \frac{V^2}{2\sigma^2 + P_N},
\end{equation}
since $Z_N$ is independent of the diffuse component $Z$. This expression can be algebraically rearranged in terms of the true $K$-factor of $H$ as follows:
\begin{equation}\label{eq:awgn_int1}
    \frac{1}{K_N} = \frac{2\sigma^2}{V^2} + \frac{P_N}{V^2} = \frac{1}{K} + \frac{P_N}{V^2}.
\end{equation}
On the other hand, the SNR is defined as
\begin{equation}
    \mathrm{SNR} = \frac{\Omega}{P_N} = \frac{V^2 + 2\sigma^2}{P_N} = \frac{V^2 + V^2/K}{P_N},
\end{equation}
which yields the ratio
\begin{equation}
    \frac{V^2}{P_N} = \frac{\mathrm{SNR}}{1 + 1/K}.
\end{equation}
Substituting this relation into \eqref{eq:awgn_int1}, the final expression relating $K_N$, $K$, and $\mathrm{SNR}$ is obtained:
\begin{equation}
    K_N = \left(\frac{1}{K} + \left[1 + \frac{1}{K}\right]\frac{1}{\mathrm{SNR}}\right)^{-1}.
\end{equation}

\section{Lowest Reliably Estimable $K$-Factor Curves in the Presence of Additive White Gaussian Noise}
As shown in Fig.~3 of the main manuscript, three distinct boundary curves delimit the reliably estimable $K$-factor depending on the target metric. Firstly, when the estimated effective $K$-factor is compared with its actual value [curve of Fig.~3(a)], the boundary admits a closed-form expression derived directly from equation~(16):
\begin{equation}\label{eq:implicitA}
    [\mathrm{SNR}]_{\mathrm{dB}} = [K_{\mathrm{min}}(\varepsilon,p)]_{\mathrm{dB}} + 10\log_{10}\frac{K+1}{K - K_{\mathrm{min}}(\varepsilon,p)}.
\end{equation}
In contrast, the boundary curves in Figs.~3(b)--3(c) require additional analytical treatment to be captured in closed form.

In the case of the boundary curve in Fig.~3(b), the SNR is unknown. Thus, the error $|[\hat{K}_N]_{\mathrm{dB}} - [K]_{\mathrm{dB}}|$ is assessed, and the reliably estimable $K$-factor region is defined by $P(|[\hat{K}_N]_{\mathrm{dB}} - [K]_{\mathrm{dB}}|\leq\varepsilon)\geq p$. The corresponding boundary is given by the equality
\begin{equation}
    P(-\varepsilon\leq[\hat{K}_N]_{\mathrm{dB}}-[K]_{\mathrm{dB}}\leq\varepsilon) = p.
\end{equation}
This condition can be rewritten in terms of the effective $K$-factor estimation error as follows:
\begin{equation}\label{eq:implicitB}
    P(-\varepsilon+\delta\leq[\hat{K}_N]_{\mathrm{dB}}-[K_N]_{\mathrm{dB}}\leq\varepsilon+\delta) = p,
\end{equation}
where $\delta = \delta(K,\mathrm{SNR})$ denotes the deterministic bias introduced by the additive noise. Its expression is derived directly from equation~(16) of the main manuscript:
\begin{equation}
    \delta(K,\mathrm{SNR}) = [K]_{\mathrm{dB}} - [K_N]_{\mathrm{dB}} = 10\log_{10}\!\left(1 + \frac{K+1}{\mathrm{SNR}}\right).
\end{equation}
Although equation~\eqref{eq:implicitB} cannot be solved explicitly to obtain an exact closed-form expression, analytical approximations can be derived for the two asymptotic regimes, namely $K\to K_{\mathrm{min}}(\varepsilon,p)$ and $K\to+\infty$. In the former regime, $\delta(K,\mathrm{SNR})\approx 0$ since $K_N\approx K$; therefore, the boundary approaches the vertical asymptote $K = K_{\mathrm{min}}(\varepsilon,p)$ of \eqref{eq:implicitA}, although at finite SNR it lies above it. Conversely, in the latter regime, $\hat{K}_N-K_N\approx 0$, indicating that the noise-induced bias $\delta(K,\mathrm{SNR})$ dominates the total error $|[\hat{K}_N]_{\mathrm{dB}} - [K]_{\mathrm{dB}}|$. Consequently, the condition $\delta(K,\mathrm{SNR}) \leq\varepsilon$ must be satisfied, whose limiting equality yields
\begin{equation}
    [\mathrm{SNR}]_{\mathrm{dB}} = 10\log_{10}\!\left(\frac{K+1}{10^{\varepsilon/10} - 1}\right).
\end{equation}
Nevertheless, this expression must be corrected to account for the asymptotic standard deviation of the $K$-factor estimation error for a large number of samples $L$, which is given by $\sigma_{\mathrm{dB}}(L) \approx \frac{10}{\log 10}\sqrt{\frac{2}{L}}$~\cite{ref:Abdi2001,ref:Tepedelenlioglu2003}. Incorporating this dispersion term yields
\begin{equation}
    [\mathrm{SNR}]_{\mathrm{dB}} = 10\log_{10}\!\left(\frac{K+1}{10^{\left(\varepsilon-z_p\frac{10}{\log 10}\sqrt{\frac{2}{L}}\right)/10} - 1}\right),
\end{equation}
where $z_p$ is the $p$-th quantile of the standard normal distribution\footnote{Note that the assumption of the standard normal distribution for the estimation error holds for high values of true $K$-factor.}. Lastly, the high-$K$ linear asymptote is recovered by considering \mbox{$K\gg1$}:
\begin{equation}
    [\mathrm{SNR}]_{\mathrm{dB}} = [K]_{\mathrm{dB}} - 10\log_{10}\!\left(10^{\left(\varepsilon-z_p\frac{10}{\log 10}\sqrt{\frac{2}{L}}\right)/10} - 1\right),
\end{equation}
which matches the unit slope observed in the MC simulations and provides a closed-form expression for the intercept $b_0$:
\begin{equation}
    b_0 = -10\log_{10}\!\left(10^{\left(\varepsilon-z_p\frac{10}{\log 10}\sqrt{\frac{2}{L}}\right)/10} - 1\right).
\end{equation}

Finally, the boundary curve in Fig.~3(c) assumes that the SNR is known. This enables the use of equation~(17) of the main manuscript to recover the true $K$-factor, shifting the focus to the estimation error $|[\hat{K}]_{\mathrm{dB}} - [K]_{\mathrm{dB}}|$. The resulting reliably estimable $K$-factor region is defined by $P(|[\hat{K}]_{\mathrm{dB}} - [K]_{\mathrm{dB}}|\leq\varepsilon)\geq p$. However, since (17) is non-linear, this inversion directly amplifies the estimation fluctuations. These amplified fluctuations can be quantified by applying first-order error propagation theory~\cite{ref:Kay1993}:
\begin{equation}
    \alpha(K,\mathrm{SNR}) \triangleq \frac{\partial[K]_{\mathrm{dB}}}{\partial[K_N]_{\mathrm{dB}}} = \frac{K_N}{K}\frac{\partial K}{\partial K_N} = 1 + \frac{K}{\mathrm{SNR} + 1}.
\end{equation}
Therefore, the relationship between the errors in the true $K$-factor and the effective $K$-factor is given by
\begin{equation}
    |[\hat{K}]_{\mathrm{dB}} - [K]_{\mathrm{dB}}| = \alpha(K,\mathrm{SNR})\,|[\hat{K}_N]_{\mathrm{dB}} - [K_N]_{\mathrm{dB}}|.
\end{equation}
This expression allows the boundary condition to be rewritten in terms of the effective $K$-factor estimation error as
\begin{equation}
    P\left(|[\hat{K}_N]_{\mathrm{dB}} - [K_N]_{\mathrm{dB}}|\leq\frac{\varepsilon}{1+K/(\mathrm{SNR} + 1)}\right) = p,
\end{equation}
where an effective error tolerance $\varepsilon_N$ can be defined as
\begin{equation}
    \varepsilon_N(K,\mathrm{SNR}) = \frac{\varepsilon}{1+K/(\mathrm{SNR} + 1)}.
\end{equation}
Consequently, the boundary curve is governed by the implicit equation $K_N = K_{\mathrm{min}}(\varepsilon_N,p)$, which again admits no closed-form solution. Nevertheless, its two asymptotic regimes can be characterised analytically. In the regime $K\to K_{\mathrm{min}}(\varepsilon,p)$, since $\mathrm{SNR}\gg K$, the amplification factor satisfies $\alpha(K,\mathrm{SNR})\to 1$ and $\varepsilon_N\to\varepsilon$; therefore, the boundary again approaches the vertical asymptote $K = K_{\mathrm{min}}(\varepsilon,p)$ of \eqref{eq:implicitA}, although at finite SNR it lies above it. Conversely, in the regime $K\to+\infty$, the bias vanishes, whereas the standard deviation of the $K$-factor estimation error is scaled by $\alpha(K,\mathrm{SNR})$, which implies that $z_{(1+p)/2}\,\sigma_{\mathrm{dB}}(L) = \varepsilon_N$. Substituting $\sigma_{\mathrm{dB}}(L)$ and $\varepsilon_N$ yields
\begin{equation}
    \mathrm{SNR} + 1 = \frac{K}{\dfrac{\log 10}{10}\dfrac{\varepsilon}{z_{(1+p)/2}}\sqrt{\dfrac{L}{2}} - 1}.
\end{equation}
Lastly, since $K\gg 1$, the high-$K$ linear asymptote emerges:
\begin{equation}
    [\mathrm{SNR}]_{\mathrm{dB}} = [K]_{\mathrm{dB}} - 10\log_{10}\left(\dfrac{\log 10}{10}\dfrac{\varepsilon}{z_{(1+p)/2}}\sqrt{\dfrac{L}{2}} - 1\right),
\end{equation}
where the intercept parameter $b_1$ is obtained in closed form as
\begin{equation}
    b_1 = -10\log_{10}\left(\dfrac{\log 10}{10}\dfrac{\varepsilon}{z_{(1+p)/2}}\sqrt{\dfrac{L}{2}} - 1\right).
\end{equation}

\section{Look-Up Values of the Lowest Reliably Estimable $K$-Factor Across Sample Sizes and SNR Regimes}
This section provides look-up tables to determine whether a given $K$-factor can be reliably estimated from $L$ envelope samples in the presence of additive noise. An estimate is deemed reliable when it lies within $\pm\varepsilon$\,dB of the true $K$-factor with probability at least~$p$. The tables cover tolerances $\varepsilon\in\{0.5, 1.0, 3.0\}$\,dB, probabilities $p\in\{0.90, 0.95, 0.99\}$, and sample sizes $L\in\{10^3, 10^4, 10^5\}$. Two cases are considered throughout: either the SNR is unknown and the raw estimate is used, or the SNR is known and used to correct the estimate. Table~\ref{tab:lookup_summary} summarises, for every combination of $L$, $\varepsilon$, and~$p$, the lowest reliable $K$-factor in the absence of noise, $K_{\mathrm{min}}$, and the minimum SNR below which no $K$-factor can be reliably estimated, together with the true $K$-factor at which this minimum occurs. Tables~\ref{tab:lookup_interval_L3}, \ref{tab:lookup_interval_L4}, and~\ref{tab:lookup_interval_L5} report, for each~$L$, the reliably estimable true $K$-factor interval—that is, both its minimum and maximum values—for SNRs ranging from $0$ to $40$\,dB. Conversely, Tables~\ref{tab:lookup_reqsnr_L3}, \ref{tab:lookup_reqsnr_L4}, and~\ref{tab:lookup_reqsnr_L5} report the SNR required to reliably estimate a true $K$-factor from $-10$ to $30$\,dB. All values were obtained via Monte Carlo simulations using the ML estimator.


\begin{table}[!t]
\centering
\footnotesize
\caption{Lowest Reliable $K$-factor without Noise ($K_{\rm min}$) and Minimum SNR for a~Reliable True $K$-factor, with the $K$-factor Where It Is Reached~(ML)}
\label{tab:lookup_summary}
\begin{tabular*}{\columnwidth}{@{\extracolsep{\fill}}cccrrr@{}}
\toprule
& & & & \multicolumn{2}{c}{$\mathrm{SNR}_{\rm min}$ ($K$) [dB]} \\
\cmidrule(lr){5-6}
$L$ & $\varepsilon$ [dB] & $p$ & $K_{\rm min}$ [dB] & Unknown SNR & Known SNR \\
\midrule
$10^{3}$ & 0.5 & 0.90 & $4.4$ & $21.2$ ($6.3$) & $14.4$ ($7.8$) \\
 &  & 0.95 & $6.6$ & $24.7$ ($8.5$) & $18.6$ ($9.4$) \\
 &  & 0.99 & $30.2$ & --- & --- \\
 & 1.0 & 0.90 & $0.2$ & $13.8$ ($3.4$) & $7.0$ ($5.7$) \\
 &  & 0.95 & $1.1$ & $15.1$ ($3.9$) & $8.3$ ($5.9$) \\
 &  & 0.99 & $2.6$ & $17.4$ ($5.0$) & $10.9$ ($6.7$) \\
 & 3.0 & 0.90 & $-3.3$ & $6.1$ ($1.6$) & $1.7$ ($4.0$) \\
 &  & 0.95 & $-2.5$ & $6.8$ ($2.1$) & $2.4$ ($4.5$) \\
 &  & 0.99 & $-1.4$ & $7.8$ ($3.2$) & $3.6$ ($5.3$) \\
\midrule
$10^{4}$ & 0.5 & 0.90 & $-1.7$ & $15.3$ ($1.4$) & $4.3$ ($5.1$) \\
 &  & 0.95 & $-1.0$ & $16.1$ ($2.4$) & $5.2$ ($5.1$) \\
 &  & 0.99 & $0.2$ & $17.5$ ($3.4$) & $6.8$ ($5.7$) \\
 & 1.0 & 0.90 & $-3.9$ & $10.6$ ($0.1$) & $1.3$ ($4.3$) \\
 &  & 0.95 & $-3.4$ & $11.2$ ($0.5$) & $2.0$ ($4.2$) \\
 &  & 0.99 & $-2.3$ & $12.1$ ($1.5$) & $3.2$ ($4.5$) \\
 & 3.0 & 0.90 & $-6.4$ & $4.1$ ($-0.8$) & $-2.2$ ($3.9$) \\
 &  & 0.95 & $-5.8$ & $4.4$ ($-0.3$) & $-1.7$ ($3.8$) \\
 &  & 0.99 & $-4.8$ & $5.1$ ($0.2$) & $-0.8$ ($3.5$) \\
\midrule
$10^{5}$ & 0.5 & 0.90 & $-5.4$ & $12.9$ ($-1.3$) & $-0.3$ ($4.1$) \\
 &  & 0.95 & $-4.8$ & $13.3$ ($-0.8$) & $0.3$ ($4.3$) \\
 &  & 0.99 & $-3.9$ & $13.9$ ($0.0$) & $1.4$ ($4.7$) \\
 & 1.0 & 0.90 & $-7.2$ & $8.9$ ($-2.3$) & $-2.5$ ($3.6$) \\
 &  & 0.95 & $-6.7$ & $9.2$ ($-1.8$) & $-1.9$ ($3.7$) \\
 &  & 0.99 & $-5.9$ & $9.7$ ($-1.1$) & $-1.1$ ($3.5$) \\
 & 3.0 & 0.90 & $-9.4$ & $2.8$ ($-2.9$) & $-5.4$ ($3.5$) \\
 &  & 0.95 & $-8.8$ & $3.0$ ($-2.6$) & $-4.9$ ($3.6$) \\
 &  & 0.99 & $-7.8$ & $3.4$ ($-1.9$) & $-4.2$ ($3.5$) \\
\bottomrule
\end{tabular*}
\par\smallskip
\parbox{\columnwidth}{\footnotesize $K_{\rm min}$: lowest true~$K$ reliably estimated without noise. $\mathrm{SNR}_{\rm min}$: lowest SNR with any reliably estimable true~$K$, for the raw (unknown SNR) or the noise-corrected (known SNR) estimate. ---:~none.}
\end{table}

\begin{table*}[!t]
\centering
\footnotesize
\renewcommand{\arraystretch}{0.92}
\caption{Reliably Estimable True $K$-factor [\textnormal{dB}] vs~SNR (ML,~$L = 10^{3}$)}
\label{tab:lookup_interval_L3}
\begin{tabular*}{\textwidth}{@{\extracolsep{\fill}}crcccccc@{}}
\toprule
& & \multicolumn{2}{c}{$p = 0.90$} & \multicolumn{2}{c}{$p = 0.95$} & \multicolumn{2}{c}{$p = 0.99$} \\
\cmidrule(lr){3-4}\cmidrule(lr){5-6}\cmidrule(lr){7-8}
$\varepsilon$ [dB] & SNR [dB] & Unknown SNR & Known SNR & Unknown SNR & Known SNR & Unknown SNR & Known SNR \\
\midrule
0.5 & $0$ & --- & --- & --- & --- & --- & --- \\
 & $5$ & --- & --- & --- & --- & --- & --- \\
 & $10$ & --- & --- & --- & --- & --- & --- \\
 & $15$ & --- & $[6.7,\,10.3]$ & --- & --- & --- & --- \\
 & $20$ & --- & $[4.9,\,17.0]$ & --- & $[7.9,\,13.2]$ & --- & --- \\
 & $25$ & $[4.6,\,12.4]$ & $[4.6,\,22.3]$ & $[7.7,\,9.6]$ & $[6.9,\,19.4]$ & --- & --- \\
 & $30$ & $[4.5,\,17.7]$ & $[4.5,\,27.3]$ & $[6.6,\,16.1]$ & $[6.7,\,24.7]$ & --- & --- \\
 & $35$ & $[4.5,\,22.9]$ & $[4.5,\,32.4]$ & $[6.5,\,21.4]$ & $[6.6,\,29.8]$ & --- & --- \\
 & $40$ & $[4.5,\,27.9]$ & $[4.5,\,37.4]$ & $[6.6,\,26.4]$ & $[6.6,\,34.8]$ & --- & --- \\
\midrule
1.0 & $0$ & --- & --- & --- & --- & --- & --- \\
 & $5$ & --- & --- & --- & --- & --- & --- \\
 & $10$ & --- & $[1.8,\,12.2]$ & --- & $[3.2,\,10.5]$ & --- & --- \\
 & $15$ & $[1.2,\,6.3]$ & $[0.7,\,17.9]$ & --- & $[1.7,\,16.6]$ & --- & $[3.3,\,14.0]$ \\
 & $20$ & $[0.4,\,12.5]$ & $[0.4,\,23.1]$ & $[1.3,\,11.9]$ & $[1.3,\,21.8]$ & $[3.2,\,10.5]$ & $[2.7,\,19.3]$ \\
 & $25$ & $[0.3,\,17.7]$ & $[0.3,\,28.1]$ & $[1.2,\,17.2]$ & $[1.1,\,26.9]$ & $[2.7,\,16.2]$ & $[2.6,\,24.5]$ \\
 & $30$ & $[0.3,\,22.8]$ & $[0.3,\,33.1]$ & $[1.1,\,22.3]$ & $[1.1,\,31.9]$ & $[2.5,\,21.3]$ & $[2.5,\,29.6]$ \\
 & $35$ & $[0.2,\,27.8]$ & $[0.2,\,38.1]$ & $[1.1,\,27.4]$ & $[1.1,\,36.9]$ & $[2.5,\,26.4]$ & $[2.5,\,34.6]$ \\
 & $40$ & $[0.2,\,32.8]$ & $[0.2,\,{>}40.0]$ & $[1.1,\,32.4]$ & $[1.1,\,{>}40.0]$ & $[2.5,\,31.4]$ & $[2.5,\,39.6]$ \\
\midrule
3.0 & $0$ & --- & --- & --- & --- & --- & --- \\
 & $5$ & --- & $[-1.0,\,12.5]$ & --- & $[-0.1,\,11.3]$ & --- & $[1.6,\,9.1]$ \\
 & $10$ & $[-2.3,\,8.8]$ & $[-2.6,\,18.4]$ & $[-1.4,\,8.5]$ & $[-1.8,\,17.3]$ & $[0.1,\,8.0]$ & $[-0.6,\,15.5]$ \\
 & $15$ & $[-3.1,\,14.3]$ & $[-3.1,\,23.6]$ & $[-2.2,\,14.1]$ & $[-2.3,\,22.5]$ & $[-1.0,\,13.8]$ & $[-1.1,\,20.8]$ \\
 & $20$ & $[-3.3,\,19.4]$ & $[-3.3,\,28.6]$ & $[-2.5,\,19.3]$ & $[-2.5,\,27.6]$ & $[-1.3,\,19.0]$ & $[-1.3,\,25.8]$ \\
 & $25$ & $[-3.3,\,24.5]$ & $[-3.3,\,33.6]$ & $[-2.5,\,24.3]$ & $[-2.5,\,32.6]$ & $[-1.4,\,24.0]$ & $[-1.4,\,30.8]$ \\
 & $30$ & $[-3.3,\,29.5]$ & $[-3.3,\,38.7]$ & $[-2.6,\,29.3]$ & $[-2.6,\,37.6]$ & $[-1.4,\,29.0]$ & $[-1.4,\,35.8]$ \\
 & $35$ & $[-3.4,\,34.5]$ & $[-3.4,\,{>}40.0]$ & $[-2.6,\,34.3]$ & $[-2.6,\,{>}40.0]$ & $[-1.4,\,34.0]$ & $[-1.4,\,{>}40.0]$ \\
 & $40$ & $[-3.4,\,39.5]$ & $[-3.4,\,{>}40.0]$ & $[-2.6,\,39.3]$ & $[-2.6,\,{>}40.0]$ & $[-1.4,\,39.0]$ & $[-1.4,\,{>}40.0]$ \\
\bottomrule
\end{tabular*}
\par\smallskip
\parbox{\textwidth}{\footnotesize Interval of true~$K$ whose raw (unknown SNR) or noise-corrected (known SNR) estimate is within $\pm\varepsilon$ of~$K$ with probability $\geq p$. ---:~no reliable~$K$. ${>}40.0$:~beyond the simulated range of~$K$.}
\par\vspace{\floatsep}
\caption{SNR [\textnormal{dB}] Required for a~Reliable Estimate of the True $K$-factor (ML,~$L = 10^{3}$)}
\label{tab:lookup_reqsnr_L3}
\begin{tabular*}{\textwidth}{@{\extracolsep{\fill}}crcccccc@{}}
\toprule
& & \multicolumn{2}{c}{$p = 0.90$} & \multicolumn{2}{c}{$p = 0.95$} & \multicolumn{2}{c}{$p = 0.99$} \\
\cmidrule(lr){3-4}\cmidrule(lr){5-6}\cmidrule(lr){7-8}
$\varepsilon$ [dB] & $K$ [dB] & Unknown SNR & Known SNR & Unknown SNR & Known SNR & Unknown SNR & Known SNR \\
\midrule
0.5 & $-10$ & --- & --- & --- & --- & --- & --- \\
 & $-5$ & --- & --- & --- & --- & --- & --- \\
 & $0$ & --- & --- & --- & --- & --- & --- \\
 & $5$ & $22.3$ & $19.5$ & --- & --- & --- & --- \\
 & $10$ & $23.1$ & $14.9$ & $25.2$ & $18.7$ & --- & --- \\
 & $15$ & $27.4$ & $18.3$ & $29.0$ & $21.3$ & --- & --- \\
 & $20$ & $32.2$ & $22.8$ & $33.6$ & $25.5$ & --- & --- \\
 & $25$ & $37.1$ & $27.7$ & $38.5$ & $30.3$ & --- & --- \\
 & $30$ & $42.1$ & $32.6$ & $43.5$ & $35.2$ & --- & --- \\
\midrule
1.0 & $-10$ & --- & --- & --- & --- & --- & --- \\
 & $-5$ & --- & --- & --- & --- & --- & --- \\
 & $0$ & --- & --- & --- & --- & --- & --- \\
 & $5$ & $14.3$ & $7.1$ & $15.3$ & $8.5$ & $17.4$ & $11.5$ \\
 & $10$ & $17.8$ & $8.4$ & $18.4$ & $9.7$ & $19.6$ & $11.9$ \\
 & $15$ & $22.4$ & $12.3$ & $22.9$ & $13.6$ & $23.9$ & $15.9$ \\
 & $20$ & $27.2$ & $17.0$ & $27.7$ & $18.2$ & $28.7$ & $20.7$ \\
 & $25$ & $32.2$ & $21.9$ & $32.7$ & $23.1$ & $33.6$ & $25.5$ \\
 & $30$ & $37.2$ & $26.9$ & $37.7$ & $28.1$ & $38.6$ & $30.4$ \\
\midrule
3.0 & $-10$ & --- & --- & --- & --- & --- & --- \\
 & $-5$ & --- & --- & --- & --- & --- & --- \\
 & $0$ & $6.5$ & $3.6$ & $7.6$ & $4.9$ & $10.3$ & $7.9$ \\
 & $5$ & $7.3$ & $1.8$ & $7.6$ & $2.5$ & $8.2$ & $3.6$ \\
 & $10$ & $11.1$ & $3.4$ & $11.3$ & $4.2$ & $11.6$ & $5.6$ \\
 & $15$ & $15.7$ & $6.9$ & $15.8$ & $7.9$ & $16.2$ & $9.6$ \\
 & $20$ & $20.6$ & $11.5$ & $20.7$ & $12.6$ & $21.0$ & $14.3$ \\
 & $25$ & $25.5$ & $16.4$ & $25.7$ & $17.5$ & $26.0$ & $19.2$ \\
 & $30$ & $30.5$ & $21.4$ & $30.7$ & $22.4$ & $31.0$ & $24.2$ \\
\bottomrule
\end{tabular*}
\par\smallskip
\parbox{\textwidth}{\footnotesize Lowest SNR above which the raw (unknown SNR) or noise-corrected (known SNR) estimate is within $\pm\varepsilon$ of the true~$K$ with probability $\geq p$. ---:~not reached for $\mathrm{SNR} \leq 50.0$\,dB.}
\end{table*}

\begin{table*}[!t]
\centering
\footnotesize
\renewcommand{\arraystretch}{0.92}
\caption{Reliably Estimable True $K$-factor [\textnormal{dB}] vs~SNR (ML,~$L = 10^{4}$)}
\label{tab:lookup_interval_L4}
\begin{tabular*}{\textwidth}{@{\extracolsep{\fill}}crcccccc@{}}
\toprule
& & \multicolumn{2}{c}{$p = 0.90$} & \multicolumn{2}{c}{$p = 0.95$} & \multicolumn{2}{c}{$p = 0.99$} \\
\cmidrule(lr){3-4}\cmidrule(lr){5-6}\cmidrule(lr){7-8}
$\varepsilon$ [dB] & SNR [dB] & Unknown SNR & Known SNR & Unknown SNR & Known SNR & Unknown SNR & Known SNR \\
\midrule
0.5 & $0$ & --- & --- & --- & --- & --- & --- \\
 & $5$ & --- & $[2.3,\,8.3]$ & --- & --- & --- & --- \\
 & $10$ & --- & $[-0.7,\,15.6]$ & --- & $[0.2,\,14.4]$ & --- & $[1.7,\,12.4]$ \\
 & $15$ & --- & $[-1.4,\,20.9]$ & --- & $[-0.7,\,19.9]$ & --- & $[0.6,\,18.0]$ \\
 & $20$ & $[-1.5,\,9.5]$ & $[-1.6,\,26.0]$ & $[-0.7,\,9.2]$ & $[-0.9,\,25.0]$ & $[0.9,\,8.4]$ & $[0.3,\,23.2]$ \\
 & $25$ & $[-1.6,\,14.9]$ & $[-1.7,\,31.0]$ & $[-0.9,\,14.7]$ & $[-1.0,\,30.0]$ & $[0.3,\,14.1]$ & $[0.2,\,28.2]$ \\
 & $30$ & $[-1.7,\,20.1]$ & $[-1.7,\,36.0]$ & $[-1.0,\,19.8]$ & $[-1.0,\,35.0]$ & $[0.2,\,19.3]$ & $[0.2,\,33.3]$ \\
 & $35$ & $[-1.7,\,25.1]$ & $[-1.7,\,{>}40.0]$ & $[-1.0,\,24.8]$ & $[-1.0,\,40.0]$ & $[0.2,\,24.3]$ & $[0.1,\,38.4]$ \\
 & $40$ & $[-1.7,\,30.1]$ & $[-1.7,\,{>}40.0]$ & $[-1.0,\,29.8]$ & $[-1.0,\,{>}40.0]$ & $[0.1,\,29.3]$ & $[0.1,\,{>}40.0]$ \\
\midrule
1.0 & $0$ & --- & --- & --- & --- & --- & --- \\
 & $5$ & --- & $[-1.6,\,13.4]$ & --- & $[-0.9,\,12.3]$ & --- & $[0.7,\,10.4]$ \\
 & $10$ & --- & $[-3.2,\,19.3]$ & --- & $[-2.6,\,18.3]$ & --- & $[-1.5,\,16.7]$ \\
 & $15$ & $[-3.5,\,8.0]$ & $[-3.7,\,24.4]$ & $[-2.8,\,7.8]$ & $[-3.2,\,23.5]$ & $[-1.4,\,7.4]$ & $[-2.1,\,22.0]$ \\
 & $20$ & $[-3.9,\,13.5]$ & $[-3.9,\,29.5]$ & $[-3.3,\,13.4]$ & $[-3.3,\,28.6]$ & $[-2.1,\,13.1]$ & $[-2.3,\,27.1]$ \\
 & $25$ & $[-3.9,\,18.7]$ & $[-3.9,\,34.5]$ & $[-3.4,\,18.6]$ & $[-3.4,\,33.6]$ & $[-2.3,\,18.3]$ & $[-2.4,\,32.1]$ \\
 & $30$ & $[-3.9,\,23.7]$ & $[-3.9,\,39.5]$ & $[-3.4,\,23.6]$ & $[-3.4,\,38.6]$ & $[-2.4,\,23.4]$ & $[-2.4,\,37.2]$ \\
 & $35$ & $[-4.0,\,28.7]$ & $[-4.0,\,{>}40.0]$ & $[-3.4,\,28.6]$ & $[-3.4,\,{>}40.0]$ & $[-2.4,\,28.4]$ & $[-2.4,\,{>}40.0]$ \\
 & $40$ & $[-4.0,\,33.7]$ & $[-4.0,\,{>}40.0]$ & $[-3.4,\,33.6]$ & $[-3.4,\,{>}40.0]$ & $[-2.4,\,33.4]$ & $[-2.4,\,{>}40.0]$ \\
\midrule
3.0 & $0$ & --- & $[-1.8,\,11.0]$ & --- & $[-0.9,\,9.8]$ & --- & $[0.9,\,7.6]$ \\
 & $5$ & $[-3.3,\,2.5]$ & $[-4.8,\,18.5]$ & $[-2.4,\,2.1]$ & $[-4.1,\,17.4]$ & --- & $[-3.0,\,15.8]$ \\
 & $10$ & $[-5.6,\,9.3]$ & $[-5.9,\,24.0]$ & $[-5.0,\,9.2]$ & $[-5.2,\,23.0]$ & $[-3.9,\,9.1]$ & $[-4.3,\,21.4]$ \\
 & $15$ & $[-6.2,\,14.7]$ & $[-6.2,\,29.0]$ & $[-5.5,\,14.6]$ & $[-5.6,\,28.1]$ & $[-4.6,\,14.5]$ & $[-4.7,\,26.5]$ \\
 & $20$ & $[-6.3,\,19.8]$ & $[-6.4,\,34.1]$ & $[-5.7,\,19.7]$ & $[-5.7,\,33.1]$ & $[-4.8,\,19.6]$ & $[-4.8,\,31.6]$ \\
 & $25$ & $[-6.4,\,24.8]$ & $[-6.4,\,39.1]$ & $[-5.8,\,24.8]$ & $[-5.8,\,38.1]$ & $[-4.8,\,24.7]$ & $[-4.8,\,36.6]$ \\
 & $30$ & $[-6.4,\,29.8]$ & $[-6.4,\,{>}40.0]$ & $[-5.8,\,29.8]$ & $[-5.8,\,{>}40.0]$ & $[-4.8,\,29.7]$ & $[-4.8,\,{>}40.0]$ \\
 & $35$ & $[-6.4,\,34.8]$ & $[-6.4,\,{>}40.0]$ & $[-5.8,\,34.8]$ & $[-5.8,\,{>}40.0]$ & $[-4.8,\,34.7]$ & $[-4.8,\,{>}40.0]$ \\
 & $40$ & $[-6.4,\,39.8]$ & $[-6.4,\,{>}40.0]$ & $[-5.8,\,39.8]$ & $[-5.8,\,{>}40.0]$ & $[-4.8,\,39.7]$ & $[-4.8,\,{>}40.0]$ \\
\bottomrule
\end{tabular*}
\par\smallskip
\parbox{\textwidth}{\footnotesize Interval of true~$K$ whose raw (unknown SNR) or noise-corrected (known SNR) estimate is within $\pm\varepsilon$ of~$K$ with probability $\geq p$. ---:~no reliable~$K$. ${>}40.0$:~beyond the simulated range of~$K$.}
\par\vspace{\floatsep}
\caption{SNR [\textnormal{dB}] Required for a~Reliable Estimate of the True $K$-factor (ML,~$L = 10^{4}$)}
\label{tab:lookup_reqsnr_L4}
\begin{tabular*}{\textwidth}{@{\extracolsep{\fill}}crcccccc@{}}
\toprule
& & \multicolumn{2}{c}{$p = 0.90$} & \multicolumn{2}{c}{$p = 0.95$} & \multicolumn{2}{c}{$p = 0.99$} \\
\cmidrule(lr){3-4}\cmidrule(lr){5-6}\cmidrule(lr){7-8}
$\varepsilon$ [dB] & $K$ [dB] & Unknown SNR & Known SNR & Unknown SNR & Known SNR & Unknown SNR & Known SNR \\
\midrule
0.5 & $-10$ & --- & --- & --- & --- & --- & --- \\
 & $-5$ & --- & --- & --- & --- & --- & --- \\
 & $0$ & $15.7$ & $8.0$ & $17.5$ & $10.6$ & --- & --- \\
 & $5$ & $16.5$ & $4.3$ & $17.0$ & $5.2$ & $17.9$ & $6.9$ \\
 & $10$ & $20.4$ & $5.8$ & $20.7$ & $6.7$ & $21.3$ & $8.3$ \\
 & $15$ & $25.0$ & $9.5$ & $25.3$ & $10.5$ & $25.8$ & $12.3$ \\
 & $20$ & $29.9$ & $14.1$ & $30.2$ & $15.1$ & $30.7$ & $16.9$ \\
 & $25$ & $34.9$ & $19.1$ & $35.2$ & $20.0$ & $35.7$ & $21.8$ \\
 & $30$ & $39.9$ & $24.0$ & $40.1$ & $25.0$ & $40.7$ & $26.7$ \\
\midrule
1.0 & $-10$ & --- & --- & --- & --- & --- & --- \\
 & $-5$ & --- & --- & --- & --- & --- & --- \\
 & $0$ & $10.6$ & $2.9$ & $11.2$ & $3.9$ & $12.6$ & $5.9$ \\
 & $5$ & $12.7$ & $1.3$ & $12.9$ & $2.0$ & $13.3$ & $3.2$ \\
 & $10$ & $16.7$ & $3.0$ & $16.9$ & $3.6$ & $17.1$ & $4.8$ \\
 & $15$ & $21.4$ & $6.3$ & $21.5$ & $7.1$ & $21.8$ & $8.4$ \\
 & $20$ & $26.3$ & $10.7$ & $26.4$ & $11.6$ & $26.6$ & $13.1$ \\
 & $25$ & $31.3$ & $15.6$ & $31.4$ & $16.5$ & $31.6$ & $17.9$ \\
 & $30$ & $36.3$ & $20.6$ & $36.4$ & $21.4$ & $36.6$ & $22.9$ \\
\midrule
3.0 & $-10$ & --- & --- & --- & --- & --- & --- \\
 & $-5$ & $7.7$ & $5.6$ & $10.1$ & $8.3$ & --- & --- \\
 & $0$ & $4.1$ & $-1.3$ & $4.4$ & $-0.6$ & $5.1$ & $0.6$ \\
 & $5$ & $6.6$ & $-2.1$ & $6.7$ & $-1.6$ & $6.8$ & $-0.7$ \\
 & $10$ & $10.6$ & $-0.5$ & $10.7$ & $0.1$ & $10.8$ & $1.2$ \\
 & $15$ & $15.3$ & $2.4$ & $15.4$ & $3.1$ & $15.5$ & $4.4$ \\
 & $20$ & $20.2$ & $6.2$ & $20.3$ & $7.2$ & $20.4$ & $8.7$ \\
 & $25$ & $25.2$ & $11.0$ & $25.2$ & $12.0$ & $25.3$ & $13.5$ \\
 & $30$ & $30.2$ & $15.9$ & $30.2$ & $16.9$ & $30.3$ & $18.5$ \\
\bottomrule
\end{tabular*}
\par\smallskip
\parbox{\textwidth}{\footnotesize Lowest SNR above which the raw (unknown SNR) or noise-corrected (known SNR) estimate is within $\pm\varepsilon$ of the true~$K$ with probability $\geq p$. ---:~not reached for $\mathrm{SNR} \leq 50.0$\,dB.}
\end{table*}

\begin{table*}[!t]
\centering
\footnotesize
\renewcommand{\arraystretch}{0.92}
\caption{Reliably Estimable True $K$-factor [\textnormal{dB}] vs~SNR (ML,~$L = 10^{5}$)}
\label{tab:lookup_interval_L5}
\begin{tabular*}{\textwidth}{@{\extracolsep{\fill}}crcccccc@{}}
\toprule
& & \multicolumn{2}{c}{$p = 0.90$} & \multicolumn{2}{c}{$p = 0.95$} & \multicolumn{2}{c}{$p = 0.99$} \\
\cmidrule(lr){3-4}\cmidrule(lr){5-6}\cmidrule(lr){7-8}
$\varepsilon$ [dB] & SNR [dB] & Unknown SNR & Known SNR & Unknown SNR & Known SNR & Unknown SNR & Known SNR \\
\midrule
0.5 & $0$ & --- & $[1.8,\,6.4]$ & --- & --- & --- & --- \\
 & $5$ & --- & $[-3.4,\,15.7]$ & --- & $[-2.7,\,14.8]$ & --- & $[-1.6,\,13.3]$ \\
 & $10$ & --- & $[-4.7,\,21.4]$ & --- & $[-4.1,\,20.5]$ & --- & $[-3.2,\,19.1]$ \\
 & $15$ & $[-4.3,\,4.0]$ & $[-5.1,\,26.5]$ & $[-3.5,\,3.8]$ & $[-4.6,\,25.6]$ & $[-2.2,\,3.4]$ & $[-3.7,\,24.3]$ \\
 & $20$ & $[-5.2,\,10.2]$ & $[-5.3,\,31.5]$ & $[-4.6,\,10.1]$ & $[-4.7,\,30.7]$ & $[-3.6,\,10.0]$ & $[-3.9,\,29.4]$ \\
 & $25$ & $[-5.3,\,15.5]$ & $[-5.3,\,36.5]$ & $[-4.7,\,15.4]$ & $[-4.8,\,35.7]$ & $[-3.9,\,15.3]$ & $[-3.9,\,34.4]$ \\
 & $30$ & $[-5.3,\,20.6]$ & $[-5.3,\,{>}40.0]$ & $[-4.8,\,20.5]$ & $[-4.8,\,{>}40.0]$ & $[-3.9,\,20.4]$ & $[-3.9,\,39.4]$ \\
 & $35$ & $[-5.3,\,25.6]$ & $[-5.3,\,{>}40.0]$ & $[-4.8,\,25.6]$ & $[-4.8,\,{>}40.0]$ & $[-3.9,\,25.4]$ & $[-3.9,\,{>}40.0]$ \\
 & $40$ & $[-5.3,\,30.6]$ & $[-5.3,\,{>}40.0]$ & $[-4.8,\,30.6]$ & $[-4.8,\,{>}40.0]$ & $[-3.9,\,30.4]$ & $[-3.9,\,{>}40.0]$ \\
\midrule
1.0 & $0$ & --- & $[-2.4,\,11.7]$ & --- & $[-1.6,\,10.6]$ & --- & $[-0.1,\,8.6]$ \\
 & $5$ & --- & $[-5.5,\,19.0]$ & --- & $[-4.9,\,18.2]$ & --- & $[-4.0,\,16.7]$ \\
 & $10$ & $[-5.0,\,1.4]$ & $[-6.6,\,24.5]$ & $[-4.2,\,1.1]$ & $[-6.1,\,23.7]$ & $[-2.7,\,0.6]$ & $[-5.2,\,22.3]$ \\
 & $15$ & $[-6.8,\,8.4]$ & $[-7.0,\,29.6]$ & $[-6.2,\,8.4]$ & $[-6.5,\,28.8]$ & $[-5.2,\,8.3]$ & $[-5.6,\,27.5]$ \\
 & $20$ & $[-7.1,\,13.8]$ & $[-7.1,\,34.6]$ & $[-6.5,\,13.8]$ & $[-6.6,\,33.8]$ & $[-5.6,\,13.7]$ & $[-5.8,\,32.5]$ \\
 & $25$ & $[-7.1,\,19.0]$ & $[-7.1,\,39.6]$ & $[-6.6,\,18.9]$ & $[-6.6,\,38.8]$ & $[-5.8,\,18.9]$ & $[-5.8,\,37.5]$ \\
 & $30$ & $[-7.2,\,24.0]$ & $[-7.2,\,{>}40.0]$ & $[-6.6,\,24.0]$ & $[-6.6,\,{>}40.0]$ & $[-5.8,\,23.9]$ & $[-5.8,\,{>}40.0]$ \\
 & $35$ & $[-7.2,\,29.0]$ & $[-7.2,\,{>}40.0]$ & $[-6.6,\,29.0]$ & $[-6.6,\,{>}40.0]$ & $[-5.8,\,28.9]$ & $[-5.8,\,{>}40.0]$ \\
 & $40$ & $[-7.2,\,34.0]$ & $[-7.2,\,{>}40.0]$ & $[-6.6,\,34.0]$ & $[-6.6,\,{>}40.0]$ & $[-5.8,\,33.9]$ & $[-5.8,\,{>}40.0]$ \\
\midrule
3.0 & $0$ & --- & $[-5.6,\,16.9]$ & --- & $[-4.9,\,15.9]$ & --- & $[-3.8,\,14.1]$ \\
 & $5$ & $[-6.9,\,3.1]$ & $[-7.9,\,23.5]$ & $[-6.2,\,3.0]$ & $[-7.2,\,22.5]$ & $[-5.2,\,2.9]$ & $[-6.3,\,20.9]$ \\
 & $10$ & $[-8.6,\,9.4]$ & $[-8.8,\,28.9]$ & $[-8.0,\,9.4]$ & $[-8.2,\,27.8]$ & $[-7.1,\,9.4]$ & $[-7.3,\,26.3]$ \\
 & $15$ & $[-9.0,\,14.8]$ & $[-9.1,\,34.0]$ & $[-8.4,\,14.8]$ & $[-8.5,\,32.9]$ & $[-7.6,\,14.7]$ & $[-7.6,\,31.4]$ \\
 & $20$ & $[-9.2,\,19.9]$ & $[-9.2,\,39.0]$ & $[-8.6,\,19.9]$ & $[-8.6,\,37.9]$ & $[-7.7,\,19.8]$ & $[-7.7,\,36.4]$ \\
 & $25$ & $[-9.2,\,24.9]$ & $[-9.2,\,{>}40.0]$ & $[-8.6,\,24.9]$ & $[-8.6,\,{>}40.0]$ & $[-7.8,\,24.9]$ & $[-7.8,\,{>}40.0]$ \\
 & $30$ & $[-9.3,\,29.9]$ & $[-9.3,\,{>}40.0]$ & $[-8.7,\,29.9]$ & $[-8.7,\,{>}40.0]$ & $[-7.8,\,29.9]$ & $[-7.8,\,{>}40.0]$ \\
 & $35$ & $[-9.3,\,34.9]$ & $[-9.3,\,{>}40.0]$ & $[-8.7,\,34.9]$ & $[-8.7,\,{>}40.0]$ & $[-7.8,\,34.9]$ & $[-7.8,\,{>}40.0]$ \\
 & $40$ & $[-9.3,\,39.9]$ & $[-9.3,\,{>}40.0]$ & $[-8.7,\,39.9]$ & $[-8.7,\,{>}40.0]$ & $[-7.8,\,39.9]$ & $[-7.8,\,{>}40.0]$ \\
\bottomrule
\end{tabular*}
\par\smallskip
\parbox{\textwidth}{\footnotesize Interval of true~$K$ whose raw (unknown SNR) or noise-corrected (known SNR) estimate is within $\pm\varepsilon$ of~$K$ with probability $\geq p$. ---:~no reliable~$K$. ${>}40.0$:~beyond the simulated range of~$K$.}
\par\vspace{\floatsep}
\caption{SNR [\textnormal{dB}] Required for a~Reliable Estimate of the True $K$-factor (ML,~$L = 10^{5}$)}
\label{tab:lookup_reqsnr_L5}
\begin{tabular*}{\textwidth}{@{\extracolsep{\fill}}crcccccc@{}}
\toprule
& & \multicolumn{2}{c}{$p = 0.90$} & \multicolumn{2}{c}{$p = 0.95$} & \multicolumn{2}{c}{$p = 0.99$} \\
\cmidrule(lr){3-4}\cmidrule(lr){5-6}\cmidrule(lr){7-8}
$\varepsilon$ [dB] & $K$ [dB] & Unknown SNR & Known SNR & Unknown SNR & Known SNR & Unknown SNR & Known SNR \\
\midrule
0.5 & $-10$ & --- & --- & --- & --- & --- & --- \\
 & $-5$ & $17.7$ & $13.1$ & --- & --- & --- & --- \\
 & $0$ & $13.1$ & $0.8$ & $13.3$ & $1.6$ & $13.9$ & $2.9$ \\
 & $5$ & $15.7$ & $-0.2$ & $15.8$ & $0.4$ & $16.0$ & $1.4$ \\
 & $10$ & $19.8$ & $1.3$ & $19.9$ & $1.9$ & $20.0$ & $2.9$ \\
 & $15$ & $24.5$ & $4.4$ & $24.6$ & $5.1$ & $24.7$ & $6.3$ \\
 & $20$ & $29.4$ & $8.7$ & $29.5$ & $9.6$ & $29.6$ & $10.9$ \\
 & $25$ & $34.4$ & $13.5$ & $34.4$ & $14.3$ & $34.6$ & $15.7$ \\
 & $30$ & $39.4$ & $18.5$ & $39.4$ & $19.3$ & $39.6$ & $20.7$ \\
\midrule
1.0 & $-10$ & --- & --- & --- & --- & --- & --- \\
 & $-5$ & $10.0$ & $3.7$ & $11.1$ & $5.1$ & $13.9$ & $8.5$ \\
 & $0$ & $9.4$ & $-1.7$ & $9.6$ & $-1.1$ & $9.8$ & $-0.1$ \\
 & $5$ & $12.3$ & $-2.4$ & $12.3$ & $-1.8$ & $12.4$ & $-0.9$ \\
 & $10$ & $16.4$ & $-0.8$ & $16.5$ & $-0.3$ & $16.5$ & $0.6$ \\
 & $15$ & $21.1$ & $2.0$ & $21.2$ & $2.6$ & $21.2$ & $3.6$ \\
 & $20$ & $26.0$ & $5.8$ & $26.1$ & $6.6$ & $26.1$ & $7.8$ \\
 & $25$ & $31.0$ & $10.5$ & $31.0$ & $11.3$ & $31.1$ & $12.7$ \\
 & $30$ & $36.0$ & $15.4$ & $36.0$ & $16.2$ & $36.1$ & $17.6$ \\
\midrule
3.0 & $-10$ & --- & --- & --- & --- & --- & --- \\
 & $-5$ & $3.2$ & $-0.8$ & $3.8$ & $0.2$ & $4.8$ & $1.9$ \\
 & $0$ & $3.4$ & $-4.7$ & $3.5$ & $-4.2$ & $3.7$ & $-3.3$ \\
 & $5$ & $6.3$ & $-5.3$ & $6.4$ & $-4.8$ & $6.4$ & $-4.1$ \\
 & $10$ & $10.5$ & $-3.7$ & $10.5$ & $-3.2$ & $10.5$ & $-2.3$ \\
 & $15$ & $15.2$ & $-1.2$ & $15.2$ & $-0.5$ & $15.3$ & $0.5$ \\
 & $20$ & $20.1$ & $2.1$ & $20.1$ & $3.0$ & $20.2$ & $4.1$ \\
 & $25$ & $25.1$ & $6.3$ & $25.1$ & $7.3$ & $25.1$ & $8.6$ \\
 & $30$ & $30.1$ & $11.0$ & $30.1$ & $12.0$ & $30.1$ & $13.6$ \\
\bottomrule
\end{tabular*}
\par\smallskip
\parbox{\textwidth}{\footnotesize Lowest SNR above which the raw (unknown SNR) or noise-corrected (known SNR) estimate is within $\pm\varepsilon$ of the true~$K$ with probability $\geq p$. ---:~not reached for $\mathrm{SNR} \leq 50.0$\,dB.}
\end{table*}